\documentclass[sigconf,natbib=false,nonacm=true]{acmart}
\AtBeginDocument{%
  }

\setcopyright{none}
\acmYear{2026}

\usepackage{multirow}
\usepackage[american]{circuitikz}
\usetikzlibrary{calc}
\usetikzlibrary{arrows.meta}
\definecolor{tealfill}{HTML}{E1F5EE}
\definecolor{grayfill}{HTML}{F1EFE8}
\definecolor{purplefill}{HTML}{EEEDFE}

\usepackage{subcaption}

\RequirePackage[
  datamodel=acmdatamodel,
  style=acmnumeric,
  ]{biblatex}

\begin{document}

\title{FullVibes: Event Detection From Full Spectrum Vibration}

\author{Yihang Yin}
\affiliation{
  \institution{University of Michigan}
  \city{Ann Arbor}
  \country{USA}}
\email{fredyin@umich.edu}

\author{Alec Zettel}
\affiliation{
  \institution{University of Michigan}
  \city{Ann Arbor}
  \country{USA}}
\email{adzettel@umich.edu}

\author{Andrew Morgan}
\affiliation{
  \institution{University of Michigan}
  \city{Ann Arbor}
  \country{USA}}
\email{andmorg@umich.edu}

\author{Jiale Zhang}
\affiliation{
  \institution{University of Michigan}
  \city{Ann Arbor}
  \country{USA}}
\email{jiale@umich.edu}

\author{Pei Zhang}
\affiliation{
  \institution{University of Michigan}
  \city{Ann Arbor}
  \country{USA}}
\email{peizhang@umich.edu}

\begin{abstract}
Human activity recognition using environmental vibration sensing offers an alternative to traditional camera-based and wearable sensing approaches. This paper presents a tabletop activity recognition system that combines a Voice Pickup Unit (VPU) and a geophone to classify mechanical interactions with a desk. Features extracted from the measured vibrations are used to train Support Vector Machine (SVM) and Random Forest classifiers. Our preliminary evaluation demonstrates that the combined-sensor SVM achieves 96.2\% classification accuracy. These results highlight the potential of integrating complementary vibration sensors for human activity recognition.
\end{abstract}


\maketitle

\section{Introduction}

Human Activity Recognition (HAR) is an important area of research in ubiquitous computing, with applications in smart environments, healthcare monitoring, and security \cite{ranasinghe2016review}. By identifying and interpreting human activities, HAR systems enable automated monitoring and provide context-aware interactions between people and their surrounding environment. Traditional HAR approaches commonly use cameras or inertial sensors such as accelerometers and gyroscopes \cite{bian2022state}. Although these approaches can provide accurate activity information, they have several limitations. Camera-based systems raise privacy concerns, whereas inertial sensors must be attached to the target being monitored, which can introduce inconvenience and discomfort, particularly in applications requiring continuous monitoring. Vibration sensing offers an alternative approach that addresses some of these limitations. By analyzing the mechanical vibrations generated through interaction with surrounding objects and surfaces, human activities can be identified.

In this work, we investigate vibration-based human activity recognition on a tabletop surface by classifying interactions with a table. Specifically, we employ a Voice Pickup Unit (VPU) and a geophone to measure vibrations generated by different tabletop interactions. Previous research has explored the use of individual vibration sensing technologies for activity recognition, such as FootprintID, which uses geophones to detect vibrations transmitted through flooring \cite{pan2017footprintid}, and SmaTable, which uses piezoelectric sensors to recognize interactions with tabletop surfaces \cite{yoshida2023smatable}. Building on these approaches, we investigate the use of two complementary vibration sensors with different frequency responses. By evaluating each sensor independently and in combination, we demonstrate that integrating the VPU and geophone can improve classification accuracy compared to using either sensor alone.

\section{System Design}

\subsection{Mechanical}

\begin{figure}[h]
    \centering
    \includegraphics[width=0.7\linewidth]{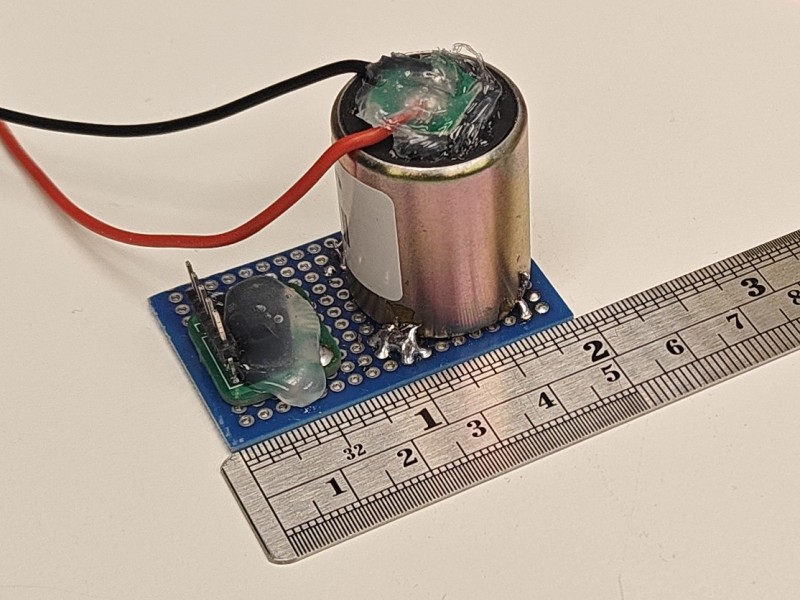}
    \caption{Protoboard with VPU and geophone (ruler for scale).}
    \label{fig:pcb}
\end{figure}

We use two sensors to detect vibration: the SM-24 geophone \cite{sm24}, and the Sonion VPU14DB01A Voice Pickup Unit \cite{sonion_sensors}. To evenly transduce vibration to both sensors, we protected the VPU with tape and hot-glue, then soldered the breakout board on a protoboard. We also attached the geophone chassis using solder, as shown in Fig.~\ref{fig:pcb}. We divided a 15-by-30 inch wooden table with a steel frame into eight 7.5-by-7.5 inch squares so that we can collect events from different positions, and affixed two such protoboards on two corners along a short edge.

\subsection{Data Acquisition}

\begin{figure}
    \centering
\begin{tikzpicture}[x=0.014cm, y=-0.014cm,
  font=\sffamily\small,
  blk/.style={draw, line width=0.8pt, rounded corners=3pt},
  wire/.style={line width=1.2pt, -{Stealth[length=2.6mm]}},
  wirel/.style={line width=1.2pt, {Stealth[length=2.6mm]}-},
  bus/.style={line width=1.2pt},
  dashbox/.style={dashed, line width=0.9pt, rounded corners=6pt},
  lbl/.style={font=\sffamily\footnotesize}
]
 
\draw[dashbox] (190,30) rectangle (650,350);
\node[anchor=west, lbl] at (204,50) {Breadboard};
 
\draw[blk, fill=grayfill] (58,64) rectangle (132,116);
\draw[blk, fill=grayfill, rounded corners=2pt] (40,122) rectangle (150,132);
\node at (95,148) {\bfseries Laptop};
 
\draw[blk, fill=tealfill, rounded corners=4pt] (235,64) rectangle (315,136);
\draw[blk, fill=tealfill, line width=0.6pt, rounded corners=2pt] (250,72) rectangle (300,98);
\node at (275,118) {\bfseries ESP32};
 
\draw[blk, fill=tealfill] (400,70) rectangle (560,126);
\node at (480,98) {\bfseries ADC};
 
\draw[blk, fill=purplefill] (370,160) rectangle (460,198);
\node[lbl] at (415,179) {LPF 400 Hz};
\draw[blk, fill=purplefill] (500,160) rectangle (590,198);
\node[lbl] at (545,179) {LPF 400 Hz};
 
\draw[blk, fill=tealfill, line join=round] (415,240) -- (455,304) -- (375,304) -- cycle;
\node at (392,295) {$-$};
\node at (438,295) {$+$};
 
\draw[blk, fill=tealfill, line join=round] (545,240) -- (585,304) -- (505,304) -- cycle;
\node at (522,295) {$-$};
\node at (568,295) {$+$};
 
\foreach \gx in {438,568}{
  \draw[line width=1.2pt, line cap=round]
    (\gx,304) -- (\gx,326)
    (\gx-8,326) -- (\gx+8,326)
    (\gx-5,330.5) -- (\gx+5,330.5)
    (\gx-2,335) -- (\gx+2,335);
}
 
\draw[wirel] (154,98) -- (235,98);
\node[lbl] at (192,86) {USB};
\draw[wirel] (319,98) -- (400,98);
\node[lbl] at (359,86) {SPI};
 
\draw[wire] (415,236) -- (415,202);
\draw[wire] (545,236) -- (545,202);
\draw[wire] (415,156) -- (415,130);
\draw[wire] (545,156) -- (545,130);
 
\draw[dashbox] (46,372) rectangle (184,582);
\node[anchor=west, lbl] at (58,386) {Protoboard};
\draw[dashbox] (488,372) rectangle (612,582);
\node[anchor=west, lbl] at (500,386) {Protoboard};
 
\draw[blk, fill=grayfill] (60,404) rectangle (170,460);
\node at (115,423) {\bfseries VPU L};
\node[lbl] at (115,441) {SEL: GND};
\draw[blk, fill=grayfill] (500,404) rectangle (600,460);
\node at (550,423) {\bfseries VPU R};
\node[lbl] at (550,441) {SEL: 3V3};
 
\draw[blk, fill=grayfill] (60,514) rectangle (170,570);
\node at (115,542) {\bfseries Geo L};
\draw[blk, fill=grayfill] (500,514) rectangle (600,570);
\node at (550,542) {\bfseries Geo R};
 
\draw[bus] (170,432) -- (387,432) .. controls (387,418) and (403,418) .. (403,432)
  -- (462,432) .. controls (462,418) and (478,418) .. (478,432) -- (500,432);
\fill (275,432) circle[radius=1.1mm];
\draw[wire] (275,432) -- (275,140);
\node[lbl] at (250,454) {I$^2$S (CLK, DAT)};
 
\draw[wire] (170,542) -- (395,542) -- (395,308);
\node[lbl] at (280,530) {Analog};
\draw[wire] (500,542) -- (470,542) -- (470,332) -- (525,332) -- (525,308);
\node[anchor=east, lbl] at (462,490) {Analog};
 
\end{tikzpicture}
    \caption{Block diagram of our data acquisition system.}
    \label{fig:block-diagram}
\end{figure}
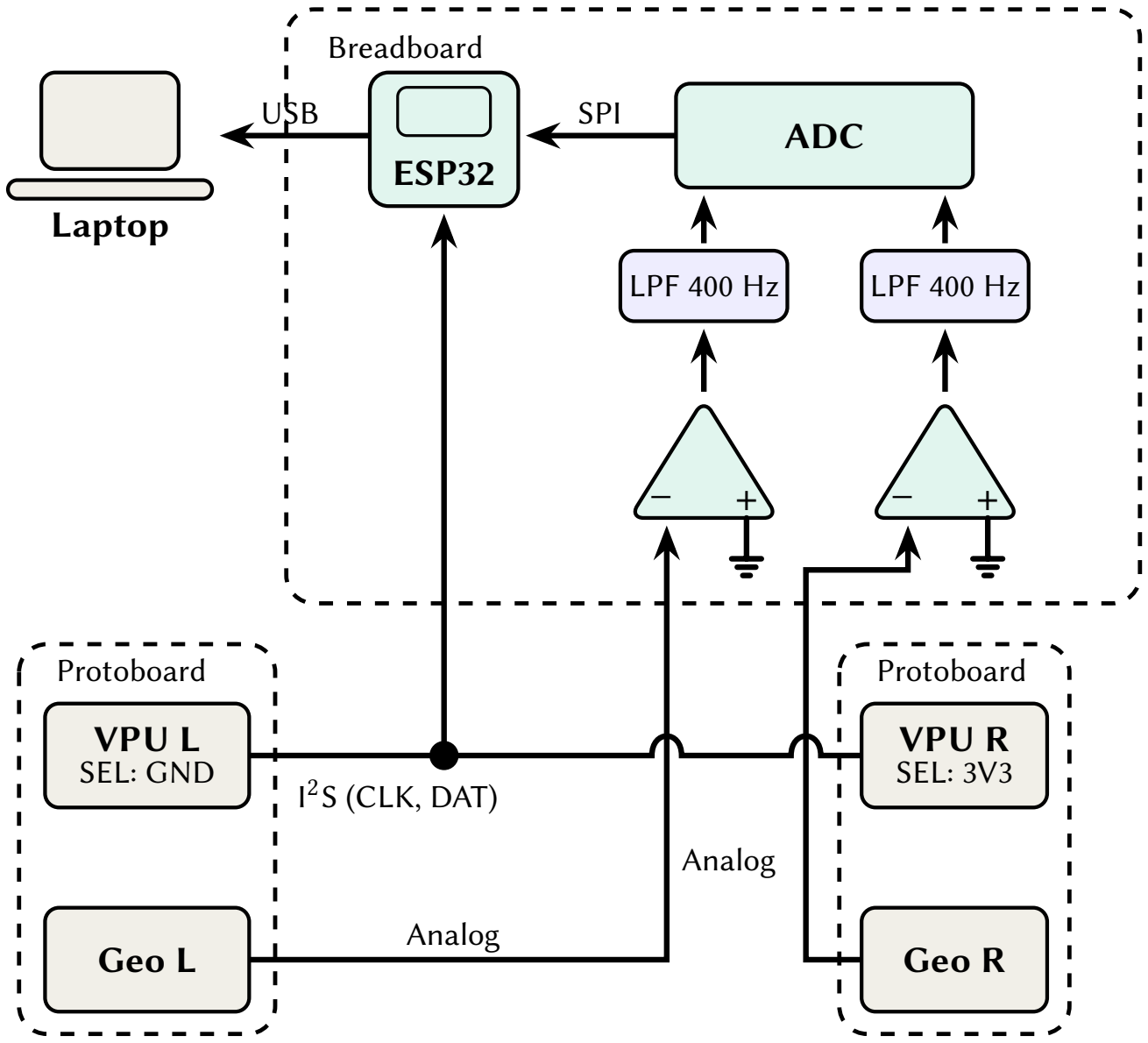

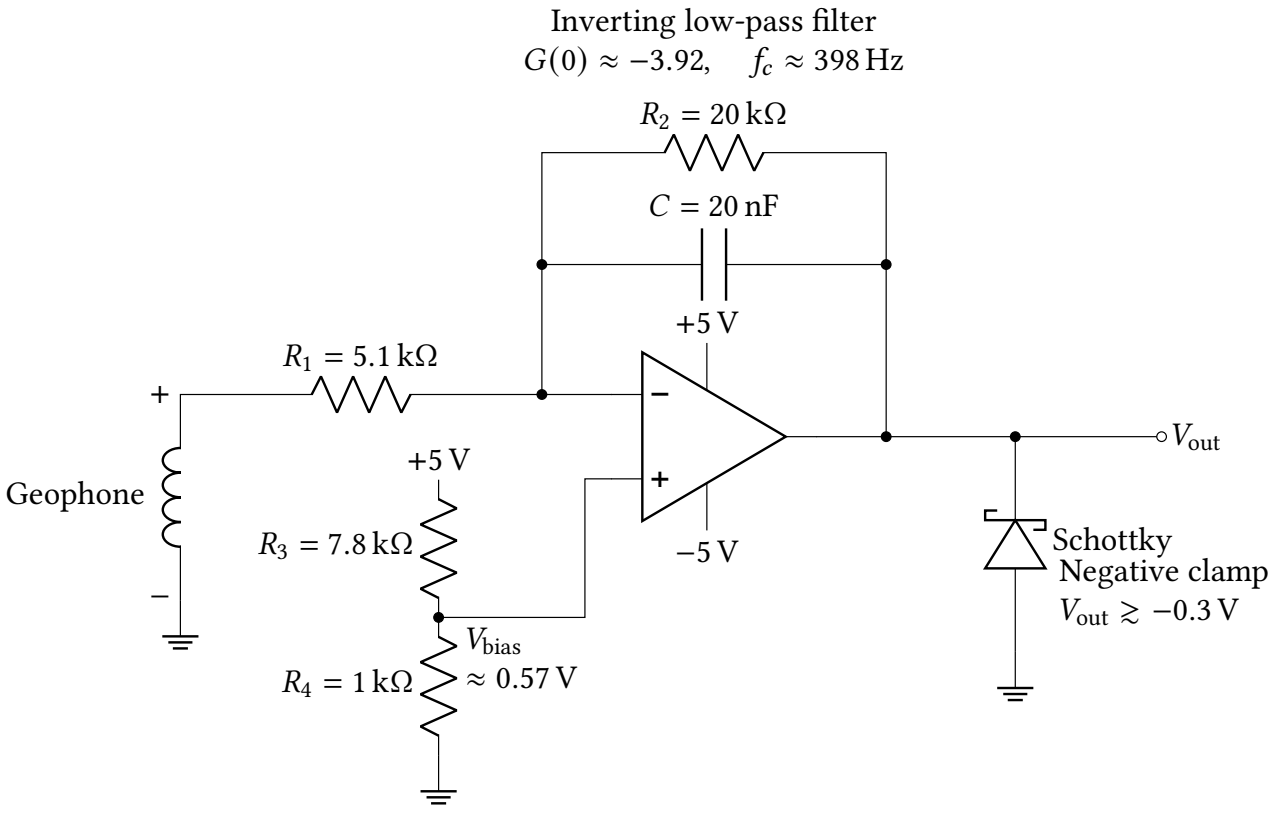
\begin{figure}[htbp]
  \centering
    \resizebox{\columnwidth}{!}{%
    \begin{circuitikz}[font=\Large]
      \node[op amp] (amp) at (7,0) {};
      \coordinate (sum) at (5,0 |- amp.-);
      \coordinate (feedback) at (9,0);
      \coordinate (bias) at (3.8,-2.1);

      \draw (0.8,-1.9) node[ground] {}
        to[L] (0.8,0 |- amp.-)
        to[R, l={$R_1=5.1\,\mathrm{k}\Omega$}] (sum)
        -- (amp.-);
      \node[left] at (0.5,-0.7) {Geophone};
      \node[left] at (0.8,0 |- amp.-) {$+$};
      \node[left] at (0.8,-1.9) {$-$};

      \draw (sum) node[circ] {} -- (5,3.3)
        to[R, l={$R_2=20\,\mathrm{k}\Omega$}] (9,3.3)
        -- (feedback);
      \draw (5,2) node[circ] {}
        to[C, l={$C=20\,\mathrm{nF}$}] (9,2) node[circ] {};
      \draw (amp.out) -- (feedback) node[circ] {}
        -- (10.5,0) node[circ] {}
        -- (12.2,0) node[ocirc] {} node[right] {$V_{\mathrm{out}}$};
      \node at (7,4.8) {Inverting low-pass filter};
      \node at (7,4.35) {$G(0)\approx-3.92,\quad f_c\approx398\,\mathrm{Hz}$};

      \draw (3.8,-0.5) node[above] {$+5\,\mathrm{V}$}
        to[R, l_={$R_3=7.8\,\mathrm{k}\Omega$}] (bias)
        node[circ] {}
        to[R, l_={$R_4=1\,\mathrm{k}\Omega$}] (3.8,-3.7)
        node[ground] {};
      \draw (bias) -- (5.5,-2.1) -- (5.5,0 |- amp.+)
        -- (amp.+);
      \node[below right, align=left] at (4,-2.1)
        {$V_{\mathrm{bias}}$\\$\approx0.57\,\mathrm{V}$};

      \draw (amp.up) -- ++(0,0.55) node[above] {$+5\,\mathrm{V}$};
      \draw (amp.down) -- ++(0,-0.55) node[below] {$-5\,\mathrm{V}$};

      \draw (10.5,-2.5) node[ground] {}
        to[sD, l_={Schottky}] (10.5,0);
      \node[right, align=left] at (10.9,-1.8)
        {Negative clamp\\$V_{\mathrm{out}}\gtrsim-0.3\,\mathrm{V}$};
    \end{circuitikz}%
  }
  \caption{Geophone preamplifier with lowpass filter and negative clamp.}
  \Description{One geophone terminal is grounded and the other connects
    through a 5.1 kiloohm resistor to the inverting input of an op-amp.
    A 20 kiloohm resistor and a 20 nanofarad capacitor connect in parallel
    from the output to the inverting input. The non-inverting input is
    biased by a divider with 7.8 kiloohms to positive 5 volts and
    1 kiloohm to ground. A Schottky diode has its anode grounded and
    cathode connected to the output to limit negative excursions.}
  \label{fig:geophone-preamp}
\end{figure}

We acquire vibration data with an ESP32-S3 devkit. The VPUs are I2S devices and share one I2S bus. The geophones output analog voltages, and are sampled by an ADC IC (MCP3004) after passing through a preamplifier circuit, shown in Fig.~\ref{fig:geophone-preamp}. This circuit transforms the approximately $\pm$ 800 mV geophone signal into the measurable range of our ADC, and eliminates any high frequency aliasing. It consists of an inverting low pass filter with a corner frequency of 400 Hz, made of LM741 Op Amps powered by $\pm$ 5 V rails. The filter has a gain of 4 and DC bias of 2.5 V. A schottkey diode is connected between the filter output and ground to clamp negative voltage spikes. 
Each VPU is sampled at 48\ kHz over I2S and each geophone at 2\ kHz from the ADC. Every 5 milliseconds, the ESP32 transmits a frame containing 240 VPU samples and 10 geophone samples per channel, along with microsecond-precision timestamps for each sample, via USB serial to a computer. This scheme ensures that all four channels are synchronized within 5 ms.

\begin{figure}
    \centering
    \includegraphics[width=\linewidth]{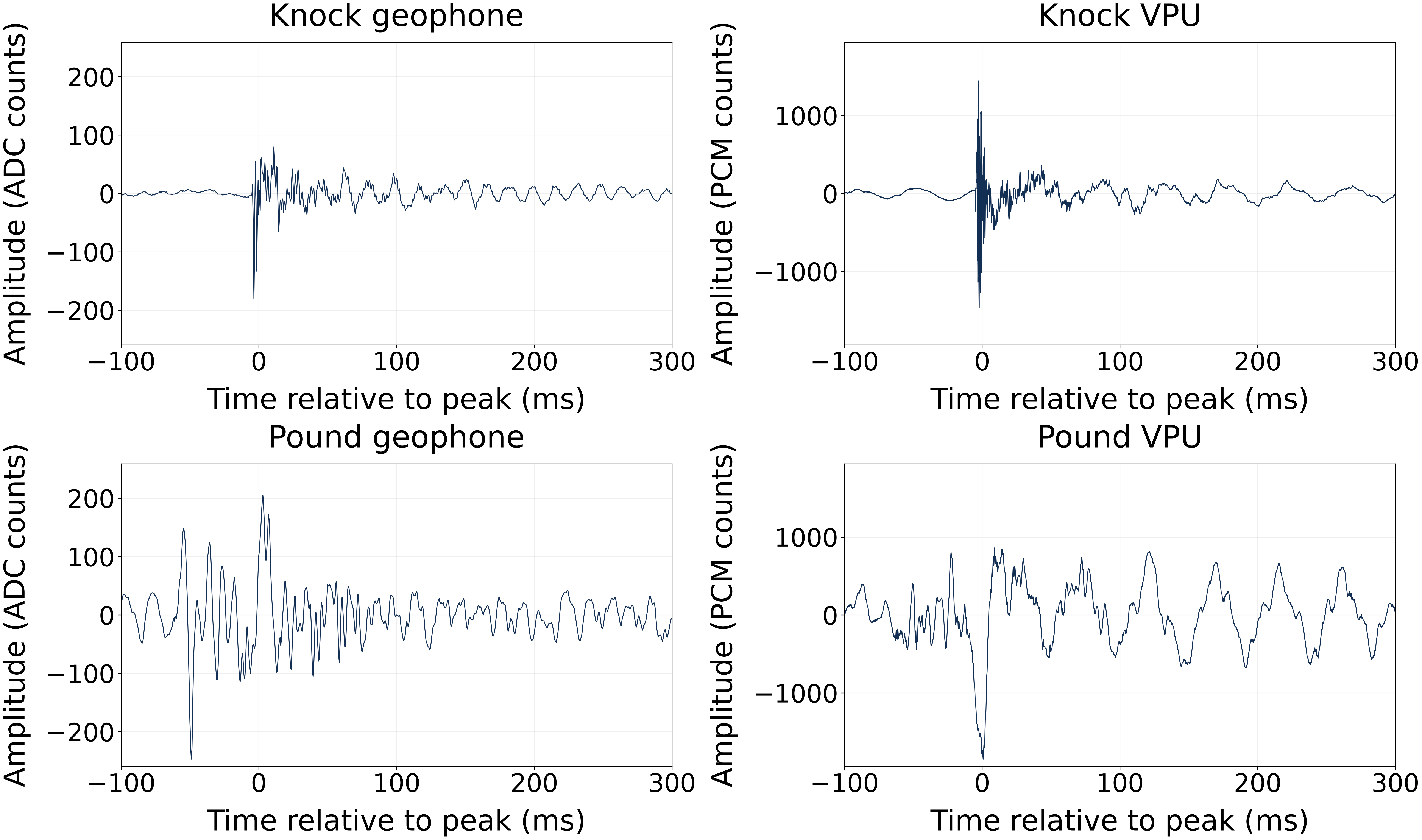}
    \caption{Waveforms captured by geophone and VPU for ``knock'' and ``pound'' events.}
    \label{fig:waveforms}
\end{figure}

\begin{figure}[htbp]
    \centering

    \begin{subfigure}[b]{0.32\linewidth}
        \centering
        \includegraphics[width=\linewidth]{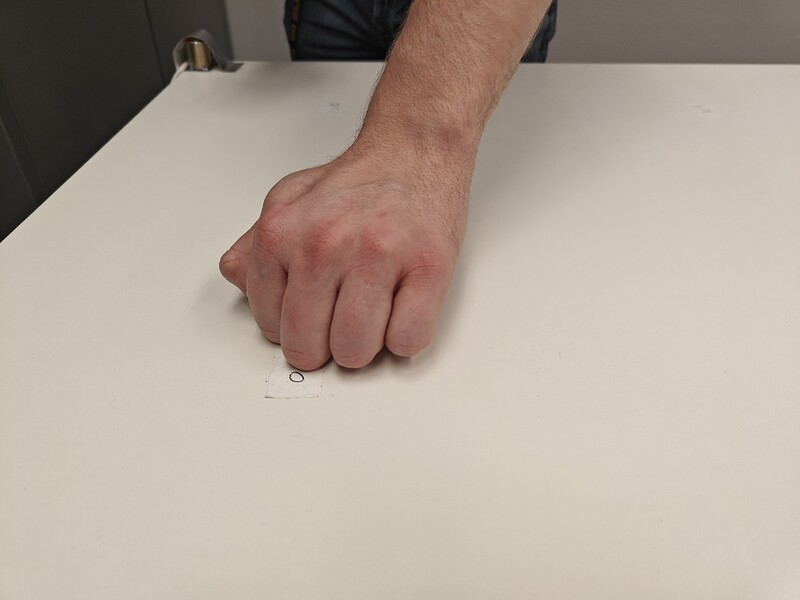}
        \caption{Knock}
        \label{fig:knock}
    \end{subfigure}
    \hfill
    \begin{subfigure}[b]{0.32\linewidth}
        \centering
        \includegraphics[width=\linewidth]{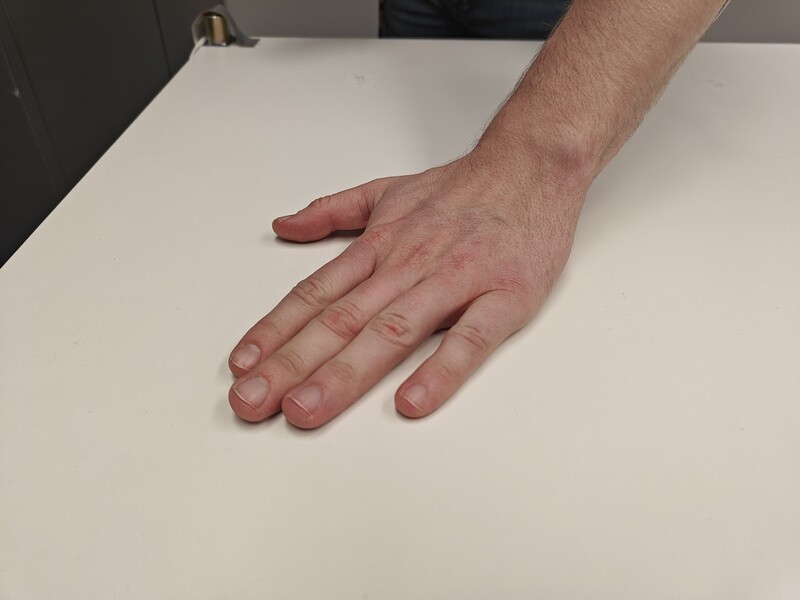}
        \caption{Smack}
        \label{fig:smack}
    \end{subfigure}
    \hfill
    \begin{subfigure}[b]{0.32\linewidth}
        \centering
        \includegraphics[width=\linewidth]{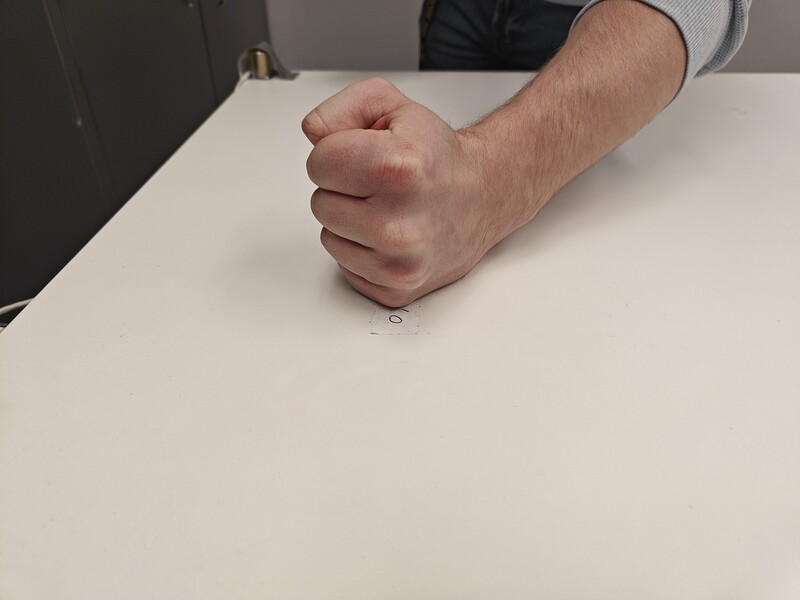}
        \caption{Pound}
        \label{fig:pound}
    \end{subfigure}

    \vspace{1em}

    \begin{subfigure}[b]{0.32\linewidth}
        \centering
        \includegraphics[width=\linewidth]{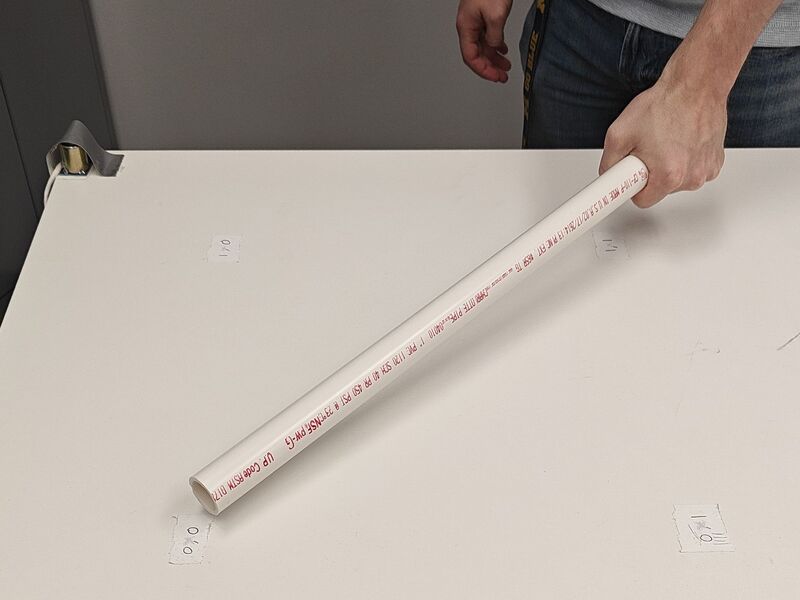}
        \caption{Tube}
        \label{fig:tube}
    \end{subfigure}
    \hspace{0.05\linewidth}
    \begin{subfigure}[b]{0.32\linewidth}
        \centering
        \includegraphics[width=\linewidth]{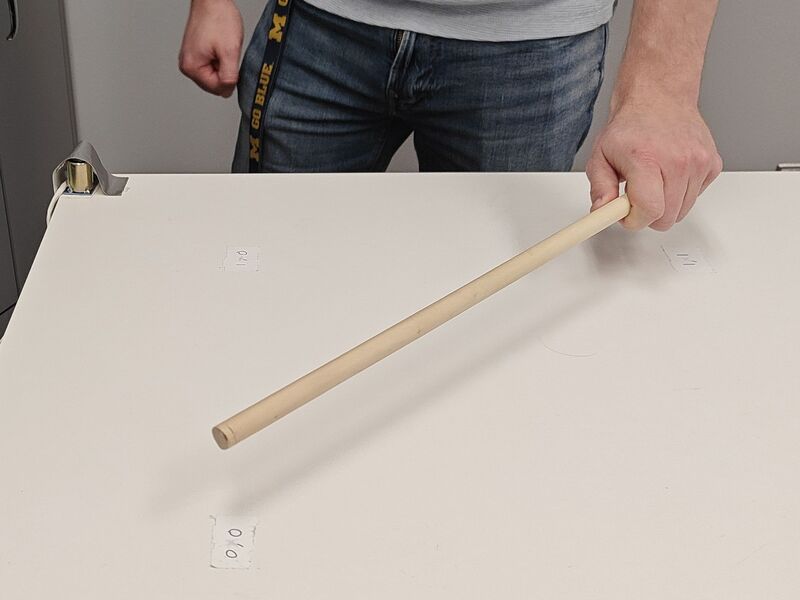}
        \caption{Stick}
        \label{fig:stick}
    \end{subfigure}

    \caption{Five events we classify.}
    \label{fig:events}
\end{figure}

We recorded 2 participants impacting 8 divisions of the table in 5 different events as shown in Fig.~\ref{fig:events}, resulting in 80 recordings. In each recording, the event is repeated 16 times at approximately 120 bpm, giving us a total of 1,280 actual impact events (example waveforms of a single event shown in Fig.~\ref{fig:waveforms}).

\subsection{Machine Learning Classifiers}

We extract individual impacts using a smoothed, fused RMS envelope from all four channels of each recording. Each detected peak was segmented into a 350 ms window comprising 50 ms before and 300 ms after the peak. This detection method yields 1,286 candidate events (1,280 expected $+$ 7 false positives $-$ 1 false negative). Each event was represented by 143 amplitude, spectral, temporal-energy, and inter-channel ratio features. We compared an RBF-kernel SVM and a 200-tree Random Forest using combined, VPU-only, and geophone-only features.

\section{Evaluation \& Discussion}

Performance was assessed using five-fold stratified cross-validation grouped by recording. SVM standardization and hyperparameter selection were performed using three-fold recording-grouped cross-validation. The combined-sensor SVM achieved 96.19\% accuracy and 0.9619 macro-F1, outperforming the combined-sensor Random Forest (92.61\%, 0.9263) and every single-sensor SVM, as shown in Table~\ref{tab:held-out-recording-results}. In a held-out-participant evaluation that trained on one participant and tested on the other, the combined SVM achieved 89.1\% accuracy (Table~\ref{tab:held-out-person-results}).

\begin{table}[htbp]
    \centering
    \caption{Held-out-recording classification performance}
    \label{tab:held-out-recording-results}
    \begin{tabular}{llrr}
        \toprule
        Classifier & Sensor configuration & Accuracy (\%) & Macro-F1 \\
        \midrule
        RBF SVM & VPU + geophone & \textbf{96.19} & \textbf{0.9619} \\
                & VPU only       & 94.17 & 0.9418 \\
                & Geophone only  & 94.01 & 0.9401 \\
        \midrule
        Random Forest & VPU + geophone & 92.61 & 0.9263 \\
                      & VPU only       & 91.84 & 0.9186 \\
                      & Geophone only  & 92.15 & 0.9216 \\
        \bottomrule
    \end{tabular}
\end{table}

Another evaluation trained each classifier on one participant’s recordings and tested it on the other participant’s recordings, then vice versa. SVM hyperparameter selection remained restricted to grouped folds within the training participant’s data. Again, the SVM classifier trained on combined sensors yielded the highest accuracy of 89.11\% and macro-F1 of 0.8893, as shown in Table~\ref{tab:held-out-person-results}.

\begin{table}[htbp]
    \centering
    \caption{Held-out-participant classification performance}
    \label{tab:held-out-person-results}
    \begin{tabular}{llrr}
        \toprule
        Classifier & Sensor configuration & Accuracy (\%) & Macro-F1 \\
        \midrule
        RBF SVM & VPU + geophone & \textbf{89.11} & \textbf{0.8893} \\
                & VPU only       & 85.07 & 0.8497 \\
                & Geophone only  & 85.54 & 0.8546 \\
        \midrule
        Random Forest & VPU + geophone & 86.86 & 0.8684 \\
                      & VPU only       & 78.38 & 0.7831 \\
                      & Geophone only  & 86.39 & 0.8631 \\
        \bottomrule
    \end{tabular}
\end{table}

\begin{figure}[htbp]
    \centering
    \includegraphics[width=\linewidth]{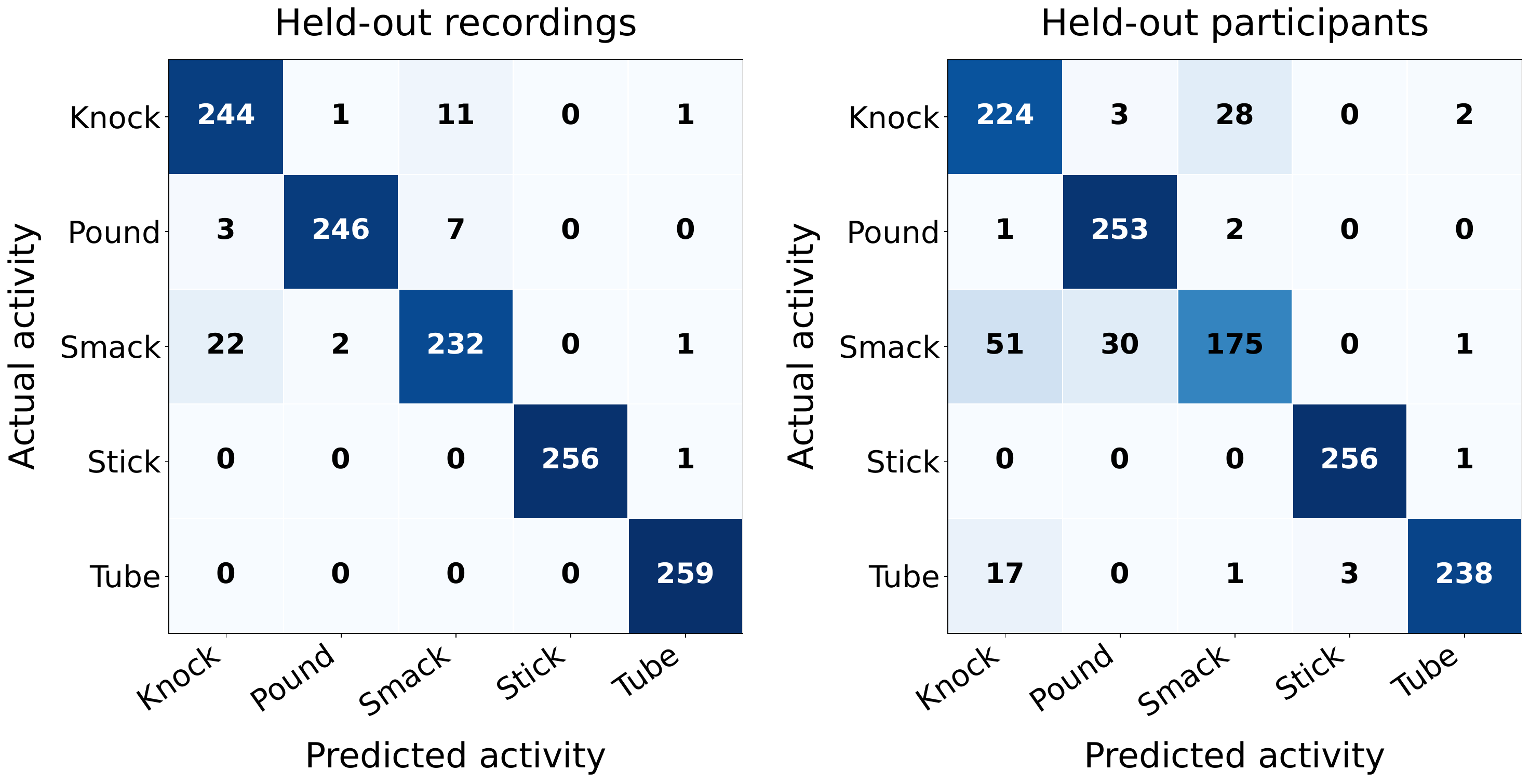}
    \caption{Confusion matrices for held-out-recording (left) and held-out-participant (right) SVM classifiers.}
    \label{fig:confusion}
\end{figure}

Confusion matrices for both trials (Fig.~\ref{fig:confusion}) show that the ``smack'' and ``knock'' events were frequently mistaken for each other. Compared to held-out-recordings, held-out-participant had a lower accuracy. While two participants is too few to draw a conclusion, this suggests difficulty generalizing the classifier to different people.

For future work, we feel the need for a more reliable and consistent method to mechanically attach sensors to the table, as we have found that re-attaching the protoboards required re-training. To generalize to more scenarios, more datasets are needed, involving more participants, more table surfaces, and more events. Another possible next step is to use sensors mounted on all four corners of the table to localize the source of impact.

\section{Conclusion}
We present a vibration-based system for classifying human interactions with a tabletop surface using SVM and Random Forest classifiers. By synchronizing measurements from a VPU and a geophone, our system successfully identifies different types of interactions with a desk. Our results demonstrate that combining the two sensors, which exhibit complementary frequency responses, improves classification accuracy compared to using either sensor independently.

\printbibliography

@article{bian2022state,
  author  = {Bian, Sizhen and Liu, Mengxi and Zhou, Bo and Lukowicz, Paul},
  title   = {The State-of-the-Art Sensing Techniques in Human Activity Recognition: A Survey},
  journal = {Sensors},
  volume  = {22},
  number  = {12},
  pages   = {4596},
  year    = {2022},
  doi     = {10.3390/s22124596}
}

@article{ranasinghe2016review,
  author  = {Ranasinghe, Suneth and Al Machot, Fadi and Mayr, Heinrich C.},
  title   = {A Review on Applications of Activity Recognition Systems with Regard to Performance and Evaluation},
  journal = {International Journal of Distributed Sensor Networks},
  year    = {2016},
  doi     = {10.1177/1550147716665520}
}

@article{pan2017footprintid,
  author  = {Pan, Shijia and Yu, Tong and Mirshekari, Mostafa and Fagert, Jonathon and Bonde, Amelie and Mengshoel, Ole J. and Noh, Hae Young and Zhang, Pei},
  title   = {FootprintID: Indoor Pedestrian Identification through Ambient Structural Vibration Sensing},
  journal = {Proceedings of the ACM on Interactive, Mobile, Wearable and Ubiquitous Technologies},
  volume  = {1},
  number  = {3},
  pages   = {89},
  year    = {2017},
  doi     = {10.1145/3130954}
}

@article{yoshida2023smatable,
  author  = {Yoshida, Makoto and Matsui, Tomokazu and Ishiyama, Tokimune and Fujimoto, Manato and Suwa, Hirohiko and Yasumoto, Keiichi},
  title   = {Smatable: A Vibration-Based Sensing Method for Making Ordinary Tables Touch-Interfaces},
  journal = {IEEE Access},
  year    = {2023},
  volume  = {11},
  pages   = {142611--142627},
  doi     = {10.1109/ACCESS.2023.3343500}
}

@misc{sonion_sensors,
  author = {{Sonion A/S}},
  title = {Sensors Product Portfolio},
  year = {2026},
  url = {https://www.sonion.com/products/sensors/},
}

@manual{sm24,
  author = {{Input/Output, Inc.}},
  title = {{SM-24 Geophone Element}},
  year = {2006},
  note = {Rev. 3}
}

\end{document}